\documentclass[a4paper,UKenglish]{lipics-v2021}
\hideLIPIcs
\usepackage{amsmath,amssymb}
\usepackage{tikz}
\usepackage{booktabs}
\usepackage{flafter}
\newcommand{\TC}{\textnormal{\textsc{3-Colouring}}}
\newcommand{\LC}{\textnormal{\textsc{List 3-Colouring}}}
\newcommand{\SAT}{\textnormal{\textsc{2-Sat}}}
\newcommand{\cn}{\nu}
\definecolor{colourone}{RGB}{185,42,47}
\definecolor{colourtwo}{RGB}{30,89,172}
\definecolor{colourthree}{RGB}{20,126,74}
\title{A polynomial-time algorithm for \TC\ on graphs of diameter 2}
\titlerunning{\TC\ on Graphs of Diameter 2}

\author{Steven Chaplick}
{Department of Advanced Computing Sciences, Faculty of Science and Engineering, Maastricht University, Maastricht, The Netherlands}
{s.chaplick@maastrichtuniversity.nl}
{https://orcid.org/0000-0003-3501-4608}
{}

\author{Alfie M. Davies}
{Department of Computer Science, Durham University, Durham, UK}
{alfie.m.davies@durham.ac.uk}
{https://orcid.org/0000-0002-4215-7343}
{Supported by Leverhulme Trust Grant RPG-2024-182.}

\author{Jiří Fiala}{Department of Applied Mathematics, Faculty of Mathematics and Physics, Charles University, Prague, Czech Republic}{fiala@kam.mff.cuni.cz}{https://orcid.org/0000-0002-8108-567X}{Supported by research grant GAČR 25-16847S of the Czech Science Foundation.} 
\author{Daniel Paulusma}
{Department of Computer Science, Durham University, Durham, UK}
{daniel.paulusma@durham.ac.uk}
{https://orcid.org/0000-0001-5945-9287}
{Supported by Leverhulme Trust Grant RPG-2024-182.}

\author{David C. Kutner}
{Department of Computer Science, Durham University, Durham, UK}
{david.c.kutner@durham.ac.uk}
{https://orcid.org/0000-0003-2979-4513}
{Supported by Leverhulme Trust RPG-2025-500.}

\author{David Mestel}
{Department of Advanced Computing Sciences, Faculty of Science and Engineering, Maastricht University, Maastricht, The Netherlands}
{david.mestel@maastrichtuniversity.nl}
{https://orcid.org/0000-0003-3186-8307}
{}

\author{Paweł Rzążewski}
{Faculty of Mathematics and Information Science, Warsaw University of Technology, Warsaw, Poland}
{pawel.rzazewski@pw.edu.pl}
{https://orcid.org/0000-0001-7696-3848}
{}

\authorrunning{Chaplick et al.}
\nolinenumbers
\begin{document}
\maketitle
\begin{abstract}
We give a polynomial-time algorithm for \LC, and hence for \TC, on $n$-vertex graphs $G$ of diameter at most $2$. Coupled with the NP-completeness of \TC\ on graphs of diameter $3$ proved by Mertzios and Spirakis, this completes the complexity dichotomy by diameter: both problems lie in P on graphs of diameter at most $2$, and are NP-complete on graphs of diameter at most $d$ for every fixed $d\geq 3$. The algorithm combines two ingredients. For $n\geq2$ and a fixed integer $s\geq1$, suppose that on each $s$-element vertex set we are given an assignment that no colouring of the instance extends. For each choice of distinct colours on a fixed edge, we use the Sauer--Shelah lemma to enumerate candidate assignments on its exclusive neighbourhoods. Testing these via \SAT\ gives a running time of $n^{O(s)}$. To obtain these forbidden assignments, we show that for every set $S$ of $s=5{,}184$ vertices we can either find a forbidden assignment on $S$, or prescribe colours on $S$ that force a partition of $V(G)$ into at most $\sqrt n$ monochromatic sets. If one of these sets contains an edge, the assignment is forbidden. Otherwise, we restrict the lists on $S$ to the prescribed colours. We then identify the vertices in each set and intersect their lists to obtain an instance of diameter at most $2$ on at most $\sqrt n$ vertices that is colourable if and only if the prescribed assignment extends to a colouring of the original instance. We obtain the partition using common neighbours, walks restricted to two colours and a counting argument. Recursion on the smaller instances supplies the remaining forbidden assignments in polynomial time.
\end{abstract}

\section{Introduction}\label{sec:intro}
For which non-negative integers $d$ can \TC\ be decided in polynomial time on graphs of diameter at most $d$? On arbitrary graphs, \TC\ is NP-complete~\cite{garey}, and Mertzios and Spirakis~\cite[Theorem~8]{mertzios} showed that hardness persists even on triangle-free graphs of diameter $3$ and radius $2$. For diameter $2$, however, they gave a subexponential algorithm running in time $2^{O(\sqrt{n\log n})}$~\cite[Observation~1 and Corollary~1]{mertzios}, leaving the complexity on graphs of diameter $2$ open. Paulusma~\cite[Open Problem~6]{paulusma} highlighted both \TC\ and \LC\ on graphs of diameter $2$ amongst the principal open problems on colouring structured graph classes.

For \LC, D\k{e}bski, Piecyk, and Rz\k{a}\.{z}ewski~\cite{debski} improved the subexponential running time to $2^{O(n^{1/3}\log^2 n)}$. Several restricted classes of diameter-$2$ graphs were also shown to admit polynomial-time algorithms for \LC. For forbidden induced cycles, Martin, Paulusma, and Smith~\cite{martin} settled graphs with no induced $C_5$ or no induced $C_6$, as well as $(C_4,C_t)$-free graphs for $t\in\{3,5,6,7,8,9\}$; Klimo\v{s}ov\'a and Sahlot~\cite{klimosova} extended the $(C_4,C_t)$-free result to every fixed $t\geq 5$, and also resolved $(C_3,C_7)$-free graphs. Murakami~\cite{murakami} settled graphs of diameter $2$ containing no $C_4$ as a subgraph. Most recently, Whittington~\cite[Theorem~1]{whittington}\footnote{An earlier version of Whittington's paper was publicly
available as a submission to STOC 2027 from 5 November to
14 December 2026.} gave a quasi-polynomial algorithm running in time $2^{O(\log^3 n)}$,
driven by partial colour assignments that no colouring extends. Independently, Albert, Brause, Krone and Scheder~\cite{albert} obtained the same running time for \TC\ on graphs of diameter~$2$ using PAC list learning.

In this paper, we show that \LC\ on graphs of diameter at most $2$ is solvable in polynomial time. All graphs are finite, simple, and undirected, and a graph has diameter at most $2$ if every two distinct vertices are adjacent or have a common neighbour. For a positive integer $k$, write $[k]=\{1,\ldots,k\}$. A {\it $3$-colouring} of a graph $G$ is a map $f:V(G)\to[3]$ such that $f(u)\neq f(v)$ for every edge $uv\in E(G)$. Following Vizing~\cite{vizing} and Erd\H{o}s, Rubin, and Taylor~\cite{erdos}, an instance of \LC\ is a pair $(G,L)$, where $L$ assigns a list $L(v)\subseteq[3]$ to each vertex $v\in V(G)$; a {\it colouring} of $(G,L)$ is a $3$-colouring $f$ of $G$ satisfying $f(v)\in L(v)$ for every $v\in V(G)$.

\begin{theorem}\label{thm:main}
There is a polynomial-time algorithm that decides whether an instance $(G,L)$ of \LC\ in which $G$ has diameter at most $2$ admits a colouring.
\end{theorem}

Setting $L(v)=[3]$ for every vertex $v$ gives the corresponding result for \TC, completing the dichotomy by diameter: \TC\ on graphs of diameter at most $d$ is solvable in polynomial time for $d\leq 2$, and is NP-complete for every fixed $d\geq 3$.

For a vertex subset $S\subseteq V(G)$, an \emph{assignment} on $S$ is a map $\varphi:S\to[3]$. An assignment $\psi$ on a superset $T\supseteq S$ \emph{extends} $\varphi$ if $\psi|_S=\varphi$. We call $\varphi$ \emph{forbidden} for $(G,L)$ if no colouring of $(G,L)$ extends $\varphi$. As in the algorithms of Albert et al.~\cite{albert} and
Whittington~\cite{whittington}, forbidden assignments on small
sets guide the search. Both algorithms exploit the existence
of forbidden assignments on vertex sets of logarithmic size.
Our approach differs in two respects. First, given a forbidden
assignment on every $s$-element vertex set, we exploit the
exclusive neighbourhoods of the endpoints of an edge and the
Sauer--Shelah lemma to decide colourability in time $n^{O(s)}$. Second, we show that, for some constant $s$, we can either find a forbidden assignment on a given $s$-element vertex set or reduce the extension question for some assignment on that set to an instance on at most $\sqrt n$ vertices.

We first explain the role of the forbidden assignments. Suppose that one is known on every $s$-element subset of $V(G)$, where $s$ is a fixed constant. Fixing the colours on an edge $uv$, say $1$ on $u$ and $2$ on $v$, leaves at most two available colours at each vertex of its exclusive neighbourhoods. We pair the vertices of an $s$-set in the first neighbourhood with those of an $s$-set in the second. If a pair is adjacent, assigning both vertices colour $3$ gives an immediate conflict. Otherwise, we use common neighbours of the paired vertices. In either case we obtain two binary assignments, one on each set, that cannot both occur in a colouring. The Sauer--Shelah lemma bounds the number of prefixes we consider on the first neighbourhood and, for each prefix at which we switch sides, the number of assignments we consider on the second. Once the closed neighbourhood of a vertex has been coloured, the diameter bound leaves at most two available colours at every remaining vertex, so extension can be decided by \SAT.

To obtain a forbidden assignment on a given set $S$, we seek an assignment $\sigma$ on $S$ that forces sufficiently large sets of vertices to receive the same colour. Such sets can be identified. If a forced monochromatic set contains an edge, then $\sigma$ is forbidden; otherwise, identifying the vertices in every set preserves the extension question. The quotient still has diameter at most $2$.

The colour-forcing argument uses common neighbours and walks. A common neighbour of vertices with different colours must receive the third colour. By prescribing colours on a fixed set of vertices, we can therefore obtain walks on which only two colours are available. Colours alternate along these walks. In particular, two walks using the same pair of colours, of the same length and ending at the same vertex, must start at vertices of the same colour. We use this fact twice, with two different pairs of colours, to compare the vertices at a specified position in two arrays.

The construction is indexed by an $m\times m$ array, where $m$ is a constant chosen later. Each entry is an arbitrary vertex of $G$. The prescribed vertices lie in $3$ disjoint collections of $m^2$ sets of size $12$; the same input array is used in all three collections. In each collection we use successive common-neighbour choices to select a vertex for each row and each column. The construction either supplies a forbidden assignment or gives a list $R(X)$ of length $6m$ for every input array $X$.

Suppose $R(X)$ is defined for every input array $X$. For each position $(i,j)$ there is an assignment $\rho_{i,j}$ on the prescribed vertices, independent of the input array. If $R(X)=R(X')$ for arrays $X=(x_{i,j})$ and $X'=(x'_{i,j})$, every $3$-colouring extending $\rho_{i,j}$ gives $x_{i,j}$ and $x'_{i,j}$ the same colour. Form a graph $H_{i,j}$ on $V(G)$ by joining $x_{i,j}$ and $x'_{i,j}$ whenever they are distinct and arise from such a pair of arrays. The assignment is the same for all pairs of arrays, so every component of $H_{i,j}$ is forced to be monochromatic. Different positions may have different assignments and different component partitions.

Let $k_{i,j}$ be the number of components of $H_{i,j}$. Choose a component independently at every position and choose an input vertex from each selected component. Different combinations of components yield different lists $R(X)$: otherwise, at a position where the combinations differ, the corresponding input vertices would be joined in $H_{i,j}$. There are at most $n^{6m}$ lists, so $\prod_{i,j}k_{i,j}\leq n^{6m}$. Some position has at most $n^{6/m}$ components. Taking $m=12$ gives at most $\sqrt n$ components and uses $3\cdot12^2\cdot12=5{,}184$ prescribed vertices.

For each set $S$ of this size, we therefore either obtain a forbidden assignment directly or obtain an assignment whose extension question is equivalent to a list-colouring instance on at most $\sqrt n$ vertices. The smaller graph still has diameter at most $2$. We solve it recursively. A positive answer gives a colouring of the original instance; a negative answer makes the assignment on $S$ forbidden. If every set $S$ yields a forbidden assignment, the earlier algorithm decides colourability. The square-root decrease in the recursive instances keeps the total running time polynomial.

\section{Preliminaries}\label{sec:prelim}

Throughout, $G$ is a finite, simple, and undirected graph with $n=|V(G)|$ vertices, and $N(v)$ denotes the set of neighbours of a vertex $v\in V(G)$. We fix a linear ordering on $V(G)$ (for example, the order in which vertices appear in the input), extended lexicographically to tuples and to subsets of $V(G)$ read as increasing sequences. Whenever our algorithm makes an otherwise arbitrary choice from a finite non-empty set---such as picking an edge, a witness, or a partition index---it chooses the lexicographically least element; when we split a vertex subset into parts of prescribed sizes, we do so in increasing vertex order. Our convention for diameter at most $2$ includes the empty graph ($n=0$) and the $1$-vertex graph ($n=1$); whenever $n\geq 2$, a graph of diameter at most $2$ is connected, so every vertex has at least one neighbour.

For distinct colours $\alpha,\beta\in[3]$, their third colour is the unique element of $[3]\setminus\{\alpha,\beta\}$. Applying a permutation of $[3]$ simultaneously to all lists of an instance and to any partial assignment maps colourings to colourings and forbidden assignments to forbidden assignments; we use this freely to normalise colours.

We begin with two standard algorithmic ingredients. The first is the list-colouring version of the neighbourhood reduction used by Mertzios and Spirakis~\cite[Lemma~1 and proof of Theorem~3]{mertzios}, combining the diameter-$2$ neighbourhood condition with the reduction of list colouring on lists of size at most $2$ to \SAT~\cite[proof of Lemma~2.4]{edwards}.

\begin{lemma}[\cite{edwards,mertzios}]\label{lem:neighbourhood}
Let $(G,L)$ be an instance of \LC{} in which $G$ has diameter at most $2$, let $v\in V(G)$, and let $\varphi$ be an assignment on a set $D\subseteq V(G)$ containing $\{v\}\cup N(v)$. Then we can decide in polynomial time whether some colouring of $(G,L)$ extends $\varphi$.
\end{lemma}

\begin{proof}
If $\varphi(x)\notin L(x)$ for some $x\in D$, or if $\varphi$ assigns the same colour to both endpoints of an edge inside $D$, then no colouring extends $\varphi$. Otherwise, for each $w\in V(G)\setminus D$, define $L'(w)$ to be the set of colours in $L(w)$ not assigned by $\varphi$ to any neighbour of $w$ in $D$. The colourings of $(G,L)$ extending $\varphi$ correspond precisely to the colourings of $(G-D,L')$. Every vertex $w\in V(G)\setminus D$ is distinct from $v$ and non-adjacent to $v$, so by the diameter condition it has a neighbour $y\in N(v)\subseteq D$. Because $\varphi(y)\notin L'(w)$, we have $L'(w)\subseteq[3]\setminus\{\varphi(y)\}$ and hence $|L'(w)|\leq 2$.

If $L'(w)=\emptyset$ for some $w\in V(G)\setminus D$, then $(G-D,L')$ has no colouring. Otherwise, we reduce $(G-D,L')$ directly to \SAT, which is solvable in linear time~\cite{aspvall}: introduce a Boolean variable for each pair $(w,c)$ with $c\in L'(w)$, add clauses forcing each vertex to take exactly one colour from its list ($1$ unit clause when $|L'(w)|=1$, and two binary clauses when $|L'(w)|=2$), and for every edge $uw$ of $G-D$ and every colour $c\in L'(u)\cap L'(w)$ add the clause forbidding both $u$ and $w$ from taking colour $c$.
\end{proof}

The second ingredient enumerates binary assignments that avoid one forbidden pattern on every $s$-element subset, using the Sauer--Shelah lemma~\cite{vapnik,sauer,shelah}.

\begin{lemma}\label{lem:avoid}
Let $M=\{z_1,\ldots,z_m\}$ be an ordered set of size $m\geq 0$, let $s\geq 1$ be an integer, let $c$ and $c'$ be two distinct colours, and suppose that for every $s$-element subset $T\subseteq M$ we are given a map $\gamma_T:T\to\{c,c'\}$. Then there are at most $(m+1)^{s-1}$ maps $M\to\{c,c'\}$ that extend no $\gamma_T$, and we can enumerate all of them in time $(m+2)^{O(s)}$.
\end{lemma}

\begin{proof}
Call a prefix $p:\{z_1,\ldots,z_r\}\to\{c,c'\}$ ($0\leq r\leq m$) \emph{avoiding} if $p$ extends $\gamma_T$ for no $s$-set $T\subseteq\{z_1,\ldots,z_r\}$. Let $\mathcal{L}_0$ consist of the unique empty map on $\emptyset$. For $r=1,\ldots,m$, form $\mathcal{L}_r$ by extending every map in $\mathcal{L}_{r-1}$ to $z_r$ with colour $c$ and with colour $c'$, and keeping those extensions that are avoiding. Because every shorter prefix of an avoiding prefix is also avoiding, $\mathcal{L}_r$ is precisely the family of all avoiding prefixes of length $r$; in particular, $\mathcal{L}_m$ is the family of all avoiding full maps $M\to\{c,c'\}$.

For each $0\leq r\leq m$, every $s$-set $T\subseteq\{z_1,\ldots,z_r\}$ has a map $\gamma_T:T\to\{c,c'\}$ that is the restriction of no member of $\mathcal{L}_r$. By the Sauer--Shelah lemma~\cite{vapnik,sauer,shelah} (with $\binom{r}{j}=0$ for $j>r$, and taking $0^0=1$ when $r=j=0$),
\[
|\mathcal{L}_r|\leq\sum_{j=0}^{s-1}\binom{r}{j}\leq\sum_{j=0}^{s-1}\binom{s-1}{j}r^j=(r+1)^{s-1}\leq(m+1)^{s-1},
\]
using $\binom{r}{j}\leq r^j$ and $1\leq\binom{s-1}{j}$ for $0\leq j\leq s-1$. At step $r$, we inspect at most $2(m+1)^{s-1}$ extensions, and testing each extension scans $\binom{r}{s}$ subsets of size $s$ (none when $r<s$, and at most $m^s$ subsets of size $s\leq m$ when $r\geq s$). Thus, the total running time is $(m+2)^{O(s)}$.
\end{proof}

Finally, we fix our choices of common neighbours. For vertices $u,v\in V(G)$ (not necessarily distinct), let $\cn(u,v)$ denote the least vertex in $N(u)\cap N(v)$ if this intersection is non-empty; otherwise, we say that $\cn(u,v)$ is undefined. Thus $\cn(u,v)=\cn(v,u)$ whenever these vertices are defined, and the choice can be computed in polynomial time by scanning adjacency lists.

\begin{observation}\label{obs:common}
Let $G$ be a graph of diameter at most $2$ with $n\geq 2$ vertices, and let $u,v\in V(G)$.
\begin{enumerate}
\item[(a)] If $\cn(u,v)$ is undefined, then $u\neq v$ and $uv\in E(G)$; in particular, $f(u)\neq f(v)$ for every $3$-colouring $f$ of $G$.
\item[(b)] If $\cn(u,v)$ is defined, then $f(\cn(u,v))\notin\{f(u),f(v)\}$ for every $3$-colouring $f$ of $G$; in particular, if $f(u)\neq f(v)$, then $f(\cn(u,v))$ is the third colour of $\{f(u),f(v)\}$.
\end{enumerate}
\end{observation}

\begin{proof}
Since $n\geq 2$ and $G$ has diameter at most $2$, every vertex has a neighbour, so $\cn(u,u)$ is defined. Two distinct non-adjacent vertices share a common neighbour by definition, so $\cn(u,v)$ can be undefined only when $u\neq v$ and $uv\in E(G)$, giving (a). Part (b) holds because $\cn(u,v)$ is adjacent to both $u$ and $v$.
\end{proof}

\section{Deciding colourability from forbidden assignments}\label{sec:forbidden}

We now show that knowing one forbidden assignment on every $s$-element subset of vertices suffices to decide colourability in time $n^{O(s)}$. Fixing the colours on an edge $uv$ leaves binary palettes on its two exclusive neighbourhoods $A$ and $B$. Pairing $s$-sets on opposite sides produces incompatible pairs of binary assignments. We use Lemma~\ref{lem:avoid} to enumerate a family of prefixes on $A$. For each extension that first leaves this family, we use the lemma again to enumerate candidate assignments on $B$. Lemma~\ref{lem:neighbourhood} tests the full assignments obtained on either side.

\begin{lemma}\label{lem:forbidden}
Let $s\geq 1$ be an integer, and let $(G,L)$ be an instance of \LC{} on $n\geq 2$ vertices in which $G$ has diameter at most $2$. Suppose that for every $s$-element subset $U\subseteq V(G)$ we are given a forbidden assignment $\theta_U$ on $U$. Then we can decide in time $n^{O(s)}$ whether $(G,L)$ admits a colouring.
\end{lemma}

\begin{proof}
Since $n\geq 2$ and $G$ has diameter at most $2$, the graph $G$ has an edge $uv$. Every colouring assigns $u$ and $v$ distinct colours, so we test each of the six ordered pairs of distinct colours in $[3]$ and answer yes if and only if at least one pair is accepted. By permuting the colours (in $L$ and in every given assignment $\theta_U$), it suffices to decide whether $(G,L)$ admits a \emph{relevant} colouring; that is, a colouring $f$ with $f(u)=1$ and $f(v)=2$.

Every relevant colouring assigns colour $3$ to every common neighbour of $u$ and $v$. Let $\varphi_0$ be the assignment on $\{u,v\}\cup(N(u)\cap N(v))$ giving $1$ to $u$, $2$ to $v$, and $3$ to every vertex of $N(u)\cap N(v)$, and let $A=N(u)\setminus\bigl(N(v)\cup\{v\}\bigr)$ and $B=N(v)\setminus\bigl(N(u)\cup\{u\}\bigr)$ be the two disjoint exclusive neighbourhoods. Every relevant colouring uses only colours from $\{2,3\}$ on $A$, and only colours from $\{1,3\}$ on $B$. List $A=\{a_1,\ldots,a_{|A|}\}$ and $B=\{b_1,\ldots,b_{|B|}\}$ in increasing vertex order, and note that $|A|\leq n-2$ and $|B|\leq n-2$.

If $|A|<s$, there are at most $2^s\leq n^s$ maps $p:A\to\{2,3\}$; we test whether $\varphi_0\cup p$ extends to a colouring of $(G,L)$ for each $p$ using Lemma~\ref{lem:neighbourhood} (applied to $u$), and accept if and only if at least one test succeeds. Likewise, if $|B|<s$, we test all at most $2^s\leq n^s$ maps $q:B\to\{1,3\}$ using Lemma~\ref{lem:neighbourhood} (applied to $v$).

Assume now that $|A|\geq s$ and $|B|\geq s$; in particular, $s\leq n-2$. We first convert the given forbidden assignments into incompatible pairs of binary assignments on $s$-sets of $A$ and $B$.

\begin{claim}\label{cl:patterns}
For every pair of $s$-element subsets $T\subseteq A$ and $W\subseteq B$, we can compute in time $n^{O(s)}$ maps $\alpha_{T,W}:T\to\{2,3\}$ and $\beta_{T,W}:W\to\{1,3\}$ such that no colouring of $(G,L)$ extends both $\alpha_{T,W}$ and $\beta_{T,W}$.
\end{claim}

\begin{proof}[Proof of the claim]
Write $T=\{x_1,\ldots,x_s\}$ and $W=\{y_1,\ldots,y_s\}$ in increasing order; since $A\cap B=\emptyset$, we have $x_j\neq y_j$ for every $j$. If $x_jy_j\in E(G)$ for some $j$, set $\alpha_{T,W}(x_j)=\beta_{T,W}(y_j)=3$, and assign colour $2$ to all remaining vertices of $T$ and colour $1$ to all remaining vertices of $W$; no $3$-colouring of $G$ extends both maps.

Otherwise, $x_j$ and $y_j$ are distinct and non-adjacent for every $j$, so $z_j=\cn(x_j,y_j)$ is defined by Observation~\ref{obs:common}(a). The ordered $s$-tuple $(z_1,\ldots,z_s)$ admits a missing colour tuple $(c_1,\ldots,c_s)\in[3]^s$ that no colouring $f$ of $(G,L)$ can realise as $(f(z_1),\ldots,f(z_s))$: if $z_j=z_k$ for some $j<k$, set $c_j=1$, $c_k=2$, and $c_\ell=3$ for all other $\ell$; otherwise, $U=\{z_1,\ldots,z_s\}$ has size $s$ and we set $c_j=\theta_U(z_j)$ for every $j\in[s]$. Because $\{2,3\}\times\{1,3\}$ contains an ordering of every unordered pair of distinct colours, for each $j\in[s]$ we assign $(\alpha_{T,W}(x_j),\beta_{T,W}(y_j))$ to be $(2,3)$ if $c_j=1$, $(3,1)$ if $c_j=2$, and $(2,1)$ if $c_j=3$. By Observation~\ref{obs:common}(b), any colouring $f$ of $(G,L)$ extending both $\alpha_{T,W}$ and $\beta_{T,W}$ satisfies $f(z_j)=c_j$ for every $j\in[s]$ (even if some $z_j$ also belongs to $T\cup W$), contradicting the choice of $(c_1,\ldots,c_s)$.
\end{proof}

Compute and store $(\alpha_{T,W},\beta_{T,W})$ for all $s$-sets $T\subseteq A$ and $W\subseteq B$. For each $0\leq r\leq|A|$, write $A_r=\{a_1,\ldots,a_r\}$. A prefix $p:A_r\to\{2,3\}$ \emph{covers} an $s$-set $W\subseteq B$ if $p$ extends $\alpha_{T,W}$ for some $s$-set $T\subseteq A_r$. Otherwise, $p$ leaves $W$ \emph{uncovered}. For fixed $W$ and $r$, Lemma~\ref{lem:avoid} enumerates all prefixes leaving $W$ uncovered. Once $p$ covers every $W$, Claim~\ref{cl:patterns} gives a pattern on each $W$ that no colouring extending $p$ can realise. We can then apply Lemma~\ref{lem:avoid} to $B$. This gives the following three steps:

\begin{enumerate}
\item For every $s$-set $W\subseteq B$ and every length $0\leq r\leq|A|$, apply Lemma~\ref{lem:avoid} to $A_r$ with $\{\alpha_{T,W}\}_{T\subseteq A_r,\,|T|=s}$ to enumerate all prefixes $p:A_r\to\{2,3\}$ extending no such $\alpha_{T,W}$. Let $\mathcal{U}$ be the union of these lists over all $W$ and $r$.
\item For every full assignment $p:A\to\{2,3\}$ in $\mathcal{U}$, test with Lemma~\ref{lem:neighbourhood} (applied to $u$) whether some colouring of $(G,L)$ extends $\varphi_0\cup p$.
\item For every prefix $p'\in\mathcal{U}$ of length $r<|A|$ and each of its two $1$-vertex extensions $p:A_{r+1}\to\{2,3\}$ (assigning colour $2$ or $3$ to $a_{r+1}$) such that $p\notin\mathcal{U}$: for every $s$-set $W\subseteq B$, choose an $s$-set $T\subseteq A_{r+1}$ such that $p$ extends $\alpha_{T,W}$ (which exists because $p\notin\mathcal{U}$) and set $\beta_W=\beta_{T,W}$. Apply Lemma~\ref{lem:avoid} to $B$ with $\{\beta_W\}_{W\subseteq B,\,|W|=s}$ to enumerate all full maps $q:B\to\{1,3\}$ extending no $\beta_W$, and for each $q$ test with Lemma~\ref{lem:neighbourhood} (applied to $v$) whether some colouring of $(G,L)$ extends $\varphi_0\cup q$.
\end{enumerate}
We accept this ordered colour pair if and only if at least one test in step~2 or step~3 succeeds.

We must show that this procedure is correct and runs in time $n^{O(s)}$. Soundness holds because every test in step~2 or step~3 calls Lemma~\ref{lem:neighbourhood} on an extension of $\varphi_0$ whose domain contains $\{u\}\cup N(u)$ or $\{v\}\cup N(v)$, respectively, so a positive test certifies a relevant colouring. Conversely, suppose that $f$ is a relevant colouring of $(G,L)$. Because $|B|\geq s$, the empty prefix $f|_{A_0}$ vacuously avoids every $\alpha_{T,W}$ with $T\subseteq\emptyset$ and therefore lies in $\mathcal{U}$. Hence, either $f|_A\in\mathcal{U}$---in which case step~2 tests $\varphi_0\cup f|_A$ and succeeds---or there is a least length $r+1\in\{1,\ldots,|A|\}$ such that $p=f|_{A_{r+1}}\notin\mathcal{U}$. In the latter case, $p'=f|_{A_r}\in\mathcal{U}$, so step~3 processes $p$. For every $s$-set $W\subseteq B$, the colouring $f$ extends $p$ and hence extends $\alpha_{T,W}$ for the chosen set $T$; by Claim~\ref{cl:patterns}, $f|_B$ extends no $\beta_W$. Thus, Lemma~\ref{lem:avoid} enumerates $q=f|_B$, and since $f$ extends $\varphi_0\cup f|_B$, its test in step~3 succeeds.

Finally, we bound the running time. Since $|A|+2\leq n$, $|B|+2\leq n$, and $s\leq n-2$, there are at most $\binom{|A|}{s}\binom{|B|}{s}\leq n^{2s}$ pairs $(T,W)$, so precomputing them takes time $n^{O(s)}$. In step~1, we invoke Lemma~\ref{lem:avoid} $(|A|+1)\binom{|B|}{s}\leq n\cdot n^s$ times, each on a set of size $r\leq n-2$, taking time $(r+2)^{O(s)}\leq n^{O(s)}$ and returning at most $(r+1)^{s-1}\leq n^{s-1}$ prefixes; hence $|\mathcal{U}|\leq n^{2s}$ and step~1 takes time $n^{O(s)}$. Step~2 runs Lemma~\ref{lem:neighbourhood} at most $|\mathcal{U}|\leq n^{2s}$ times. Step~3 inspects at most $2|\mathcal{U}|\leq 2n^{2s}$ extensions $p$; for each $p$, checking $p\notin\mathcal{U}$ takes time $O(|\mathcal{U}|n)\leq n^{O(s)}$, selecting the sets $T$ inspects at most $\binom{|B|}{s}\binom{r+1}{s}\leq n^{2s}$ pairs, Lemma~\ref{lem:avoid} on $B$ runs in time $(|B|+2)^{O(s)}\leq n^{O(s)}$ and outputs at most $(|B|+1)^{s-1}\leq n^{s-1}$ maps $q$, and each call to Lemma~\ref{lem:neighbourhood} takes polynomial time. Multiplying by the six colour pairs on $uv$ gives total running time $n^{O(s)}$.
\end{proof}

\section{Common neighbours and forced colours}\label{sec:forcing}

Throughout this section and Section~\ref{sec:arrays}, $G$ has diameter at most $2$ and $n\geq2$ vertices. We consider $3$-colourings of $G$ without imposing vertex lists. We seek assignments on specified vertices that force other vertices to receive equal colours. All conclusions concern colourings extending the stated assignment; the assignment itself need not be extendable.

The vertices on which we assign colours are fixed first. Input vertices may then be chosen arbitrarily. The selected common neighbours depend only on these vertices and the fixed ordering of $V(G)$, not on a colouring. Vertices selected by different common-neighbour choices may coincide, including with prescribed vertices. We use walks, allowing repeated vertices, and verify the required adjacencies directly.

\subsection{A construction using 4 prescribed vertices}

We first construct a vertex $w(x,C)$ from an input vertex $x$ and an ordered $4$-tuple $C=(e,a,b,c)$ of distinct vertices. The construction has two purposes. Assigning a colour $t$ to all vertices of $C$ will force $w(x,C)$ to colour $t$, independently of the colour of $x$. A different assignment, giving $e,a,b,c$ colours $3,1,1,1$, will force $w(x,C)$ to colour $1$ when $x$ has colour $1$, and to a colour other than $1$ when $x$ has colour $2$.

\begin{figure}[htbp]
\centering
\begin{tikzpicture}[x=1.25cm,y=1cm,every node/.style={font=\normalsize},
 vertex/.style={circle,inner sep=0pt,minimum size=9pt},line width=.8pt]
\coordinate (x) at (-4,0);
\coordinate (e) at (-2.5,-1.65);
\coordinate (g) at (-2.5,0);
\coordinate (y1) at (-1.3,1.65);
\coordinate (y2) at (1.3,1.65);
\coordinate (y3) at (2.5,0);
\coordinate (a) at (-1.3,3.05);
\coordinate (b) at (1.3,3.05);
\coordinate (c) at (4,0);
\coordinate (w) at (0,-1.65);
\draw (x)--(g)--(y1)--(y2)--(y3)--(w)--(g);
\draw (e)--(g) (a)--(y1) (b)--(y2) (c)--(y3);
\node[vertex,fill=colourone,label=below:{$x:1$}] at (x) {};
\node[vertex,fill=colourthree,label=below:{$e:3$}] at (e) {};
\node[vertex,fill=colourtwo,label=above left:{$g:2$}] at (g) {};
\node[vertex,fill=colourthree,label=above left:{$y_1:3$}] at (y1) {};
\node[vertex,fill=colourtwo,label=above right:{$y_2:2$}] at (y2) {};
\node[vertex,fill=colourthree,label=above right:{$y_3:3$}] at (y3) {};
\node[vertex,fill=colourone,label=above:{$a:1$}] at (a) {};
\node[vertex,fill=colourone,label=above:{$b:1$}] at (b) {};
\node[vertex,fill=colourone,label=below:{$c:1$}] at (c) {};
\node[vertex,fill=colourone,label=below:{$w(x,C):1$}] at (w) {};
\end{tikzpicture}
\caption{The adjacencies in \eqref{eq:local}. We assign colours $3,1,1,1$ to $e,a,b,c$ and suppose that $f(x)=1$. The displayed colours at $g,y_1,y_2,y_3,w(x,C)$ are then forced. Red, blue and green denote colours $1,2,3$; each label also gives its colour numerically. Other edges may be present. Differently labelled vertices may coincide, except for the four vertices of $C$.}
\label{fig:neighbours}
\end{figure}
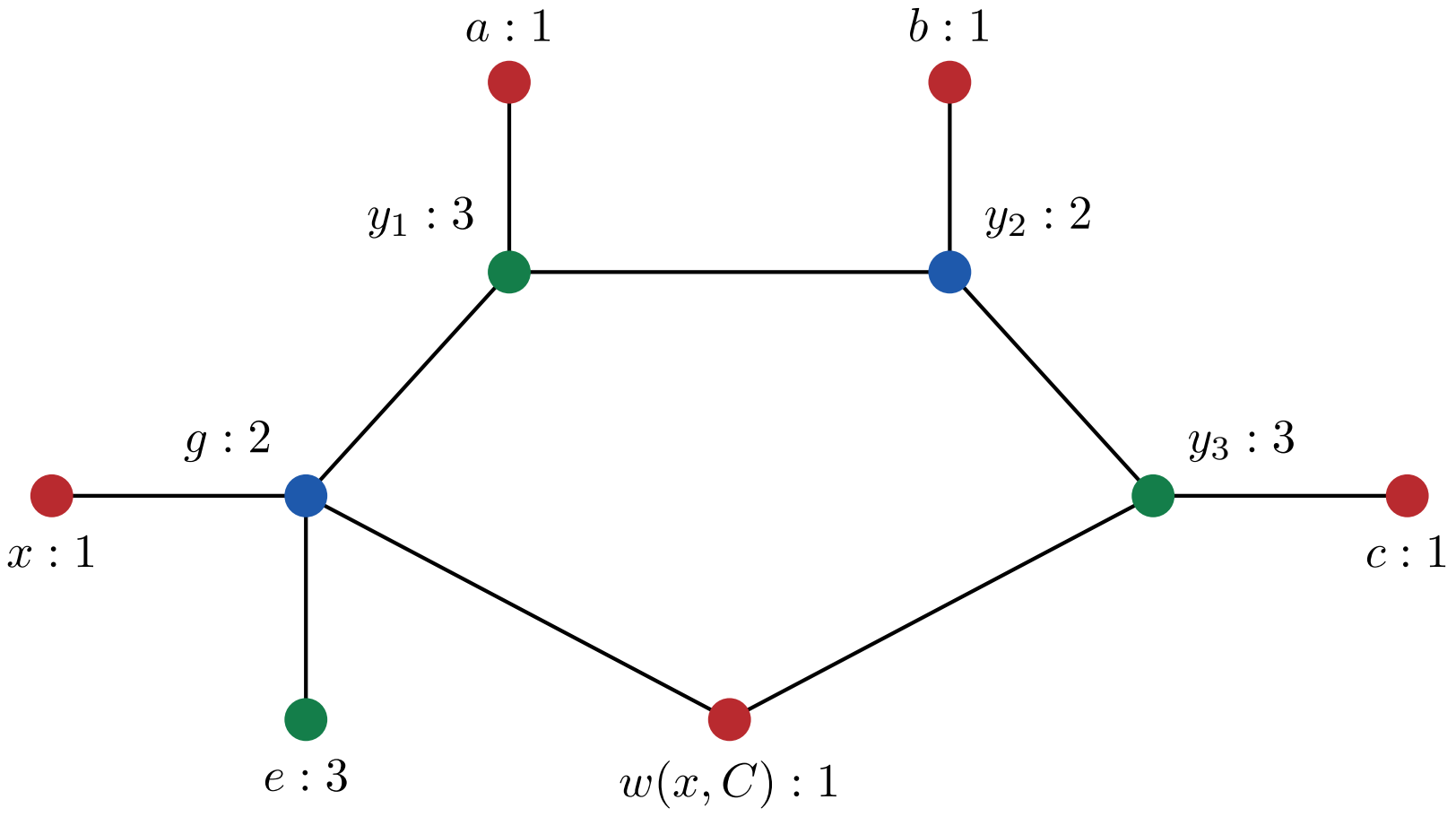

Recall that $\cn(u,v)$ is the first common neighbour of $u$ and $v$ in the fixed vertex ordering, if one exists. In order, choose
\begin{equation}\label{eq:local}
 g=\cn(x,e),\quad y_1=\cn(g,a),\quad y_2=\cn(y_1,b),\quad
 y_3=\cn(y_2,c),\quad w(x,C)=\cn(g,y_3).
\end{equation}
The vertex $w(x,C)$ is defined if all five choices exist; it is undefined as soon as a choice fails. When it is defined, $g,y_1,y_2,y_3$ is a walk in $G$, and $w(x,C)$ is adjacent to $g$ and $y_3$. The edges $eg,ay_1,by_2,cy_3$ will impose the required colour restrictions. Figure~\ref{fig:neighbours} shows the colours forced when $f(x)=1$ and $e,a,b,c$ are assigned colours $3,1,1,1$.

\begin{lemma}\label{lem:leaf}
Let $x\in V(G)$ and let $C=(e,a,b,c)$ be an ordered $4$-tuple of distinct vertices.
\begin{enumerate}[(a)]
\item For $t\in[3]$, let $\eta_t$ assign colour $t$ to every vertex of $C$. If $w(x,C)$ is defined, every $3$-colouring $f$ of $G$ extending $\eta_t$ satisfies $f(w(x,C))=t$.
\item Let $\eta$ assign colours $3,1,1,1$ to $e,a,b,c$. If $w(x,C)$ is defined, every $3$-colouring $f$ of $G$ extending $\eta$ satisfies $f(w(x,C))=1$ when $f(x)=1$, and $f(w(x,C))\in\{2,3\}$ when $f(x)=2$.
\item If $w(x,C)$ is undefined, then for each $d\in[3]$ we can compute in polynomial time an assignment on $C$ that no $3$-colouring $f$ of $G$ with $f(x)=d$ extends.
\end{enumerate}
\end{lemma}

\begin{proof}
For (a) and (b), assume that $w=w(x,C)$ is defined. Let $f$ be a $3$-colouring of $G$. We first suppose that $f(a)=f(b)=f(c)=t$ and show that $f(w)=t$ if and only if $f(g)\neq t$. If $f(g)=t$, the edge $gw$ gives $f(w)\neq t$. Otherwise, each vertex of the walk $g,y_1,y_2,y_3$ avoids $t$: this is assumed for $g$ and follows from $ay_1,by_2,cy_3\in E(G)$ for the other vertices. The remaining two colours alternate along the walk. Since the walk has length $3$, $g$ and $y_3$ receive different colours. Their common neighbour $w$ must receive colour $t$.

Under $\eta_t$, the edge $eg$ forces $f(g)\neq t$, proving (a). Under $\eta$, if $f(x)=1$, then the edges $xg,eg$ force $f(g)=2$, and the preceding argument with $t=1$ gives $f(w)=1$. If $f(x)=2$, these edges instead force $f(g)=1$. The edge $gw$ then gives $f(w)\in\{2,3\}$, proving (b). Thus the assignment on $C$ is the same in both cases; the colour at $x$ determines which conclusion applies.

For (c), fix $d\in[3]$ and let $d'<d''$ be the other two colours. Assuming $f(x)=d$, giving $e,a,b,c$ colours $d',d,d'',d'$ forces the sequence of colours
\[
 f(x)=d,\quad f(g)=d'',\quad f(y_1)=d',\quad f(y_2)=d,\quad f(y_3)=d''
\]
as far as the choices in \eqref{eq:local} are defined. At each step the newly chosen vertex is adjacent to vertices with the other two colours. Each forced colour uses only the assigned vertices up to that step.

Suppose the first missing common neighbour is among $\cn(x,e)$, $\cn(g,a)$, $\cn(y_1,b)$ and $\cn(y_2,c)$. Keep the earlier assigned colours, and give the prescribed vertex at this step the colour forced at the other vertex. Give arbitrary colours to the remaining vertices of $C$. By Observation~\ref{obs:common}(a), the two vertices at the failed step are adjacent in $G$. Any extending colouring with $f(x)=d$ would give them the same colour. If only $\cn(g,y_3)$ is missing, keep the full assignment $d',d,d'',d'$. Together with $f(x)=d$, it forces $f(g)=f(y_3)=d''$, whereas Observation~\ref{obs:common}(a) makes $g$ and $y_3$ adjacent. In either case no such colouring exists. Inspecting the five choices and assigning the colours takes polynomial time.
\end{proof}

The length-$3$ walk serves both arguments. Under the uniform assignment on $e,a,b,c$, it uses two colours and its initial and final vertices have different colours. Under the initial assignment in the proof of part (c), if $f(x)=d$ and the walk is defined, it uses three colours and its initial and final vertices have the same colour. A length-$1$ walk cannot have equally coloured ends, while a length-$2$ walk using two colours has equally coloured ends and does not force a common neighbour to the third colour.

\subsection{A construction defined for every input vertex}

The assignment in Lemma~\ref{lem:leaf}(c) excludes a specified colour at $x$. To exclude all three possibilities at once, take ordered $4$-tuples $C_1,C_2,C_3$ with pairwise disjoint vertex sets and let $K$ be the union of their vertex sets. We call $K$, together with this ordered partition, a \emph{block}; it has $12$ vertices. The condition we need is
\begin{equation}\label{eq:total}
 \text{for every }x\in V(G),\quad w(x,C_k)\text{ is defined for some }k\in[3].
\end{equation}
This can be checked by inspecting the three constructions for every $x$.

\begin{corollary}\label{cor:block}
Let $K$ be a block as defined above.
\begin{enumerate}[(a)]
\item If \eqref{eq:total} fails, we can compute in polynomial time an assignment on $K$ that no $3$-colouring of $G$ extends.
\item Suppose \eqref{eq:total} holds. For each $x$, let $w_K(x)=w(x,C_k)$ for the least $k$ for which this vertex is defined. The map $w_K:V(G)\to V(G)$ is defined on every vertex. Extend $\eta_t$ and $\eta$ to $K$ by using the corresponding assignment on each $C_k$. Every $3$-colouring extending $\eta_t$ gives $w_K(x)$ colour $t$, for every $x$. 
Every $3$-colouring $f$ extending $\eta$ gives $w_K(x)$ colour $1$ when $f(x)=1$, and a colour in $\{2,3\}$ when $f(x)=2$.
\end{enumerate}
\end{corollary}

\begin{proof}
If \eqref{eq:total} fails, choose $x$ for which all three vertices $w(x,C_k)$ are undefined. For each $k$, apply Lemma~\ref{lem:leaf}(c) with $d=k$ to obtain an assignment $\psi_k$ on $C_k$ excluding colour $k$ at $x$. Since their domains are disjoint, the union of the $\psi_k$ is an assignment on $K$. If a $3$-colouring $f$ of $G$ extended this union, it would extend $\psi_{f(x)}$, which excludes colour $f(x)$ at $x$. This proves (a). In (b), the choice of $k$ exists by \eqref{eq:total}, and Lemma~\ref{lem:leaf}(a),(b) applies to that $C_k$.
\end{proof}

Thus a block either gives a forbidden assignment or supplies a selected vertex $w_K(x)$ for every input $x$. The choice of that vertex is independent of the colouring. Giving all of $K$ colour $t$ forces all these selected vertices to colour $t$. If a $3$-colouring $f$ extends $\eta$ and $\{f(x),f(x')\}=\{1,2\}$, then $f(w_K(x))\neq f(w_K(x'))$.

\subsection{Colour propagation along walks}\label{sec:walks}

Fix pairwise disjoint blocks $K_1,\ldots,K_m$, where $m\geq1$, each satisfying \eqref{eq:total}. Choose an input tuple $\mathbf{x}=(x_1,\ldots,x_m)\in V(G)^m$ and put $u_r=w_{K_r}(x_r)$. The vertices $u_r$ exist by Corollary~\ref{cor:block}(b); they need not be distinct or adjacent. Set $q_1=u_1$ and, successively for $r\geq2$, choose $q_r=\cn(q_{r-1},u_r)$ whenever the preceding choices and this common neighbour exist. We write $q_r(\mathbf{x})$ when the input needs to be indicated. Each defined step gives the edges $q_{r-1}q_r$ and $u_rq_r$
in $G$. Thus $q_1,\ldots,q_m$ is a walk whenever the whole
sequence is defined.

This construction is closely related to the connector chains of Whittington~\cite[Section~5]{whittington}, who also exploits pairs of chains ending at the same vertex. In our construction, the vertices $u_r$ depend on the input vertices $x_r$, whereas the assignments used to compare input tuples will be independent of those tuples.

For example, with $m=3$ we choose $q_1=u_1$, $q_2=\cn(q_1,u_2)$ and $q_3=\cn(q_2,u_3)$. The edges $u_2q_2$ and $u_3q_3$ let us restrict colours along the walk $q_1,q_2,q_3$. Giving all of $K_1$ colour $1$ and all of $K_2,K_3$ colour $2$ forces the colours of $q_1,q_2,q_3$ to be $1,3,1$, in every extending colouring for which the sequence is defined.

We make this assignment explicit for any length. For $t\in[3]$, let $\alpha_t<\beta_t$ be the other two colours.
For $r\in[m]$, define $\psi_{r,t}$ on $K_1\cup\cdots\cup K_r$ by giving every vertex of $K_k$ with $2\leq k\leq r$ colour $\alpha_t$, and giving every vertex of $K_1$ colour $t$ if $r$ is odd and $\beta_t$ if $r$ is even. For a position $j\in[m]$, define $\tau_{j,t}$ on the blocks other than $K_j$: use $\psi_{j-1,t}$ on the preceding blocks when $j>1$, and give every vertex of every later block colour $t$. These assignments are chosen without knowing $\mathbf{x}$.

\begin{lemma}\label{lem:sequence}
For the fixed blocks and assignments above, the following hold.
\begin{enumerate}[(a)]
\item If $q_r(\mathbf{x})$ is defined, every $3$-colouring extending $\psi_{r,t}$ gives it colour $t$.
\item If $q_m(\mathbf{x})$ is undefined, we can compute in polynomial time an assignment on $K_1\cup\cdots\cup K_m$ that no $3$-colouring of $G$ extends.
\item Suppose $q_m(\mathbf{x})$ and $q_m(\mathbf{x}')$ are defined and are the same vertex. Fix $j\in[m]$ and $t\in[3]$. In every $3$-colouring extending $\tau_{j,t}$, the vertices $u_j=w_{K_j}(x_j)$ and $u'_j=w_{K_j}(x'_j)$ cannot receive the two different colours in $[3]\setminus\{t\}$.
\end{enumerate}
\end{lemma}

\begin{proof}
For (a), let $f$ be a $3$-colouring of $G$ extending $\psi_{r,t}$. By Corollary~\ref{cor:block}(b), $f(u_k)=\alpha_t$ for $2\leq k\leq r$. Each $q_k$ with $2\leq k\leq r$ is adjacent to $u_k$, so avoids $\alpha_t$. The initial vertex $q_1=u_1$ has colour $t$ or $\beta_t$, as specified by $\psi_{r,t}$. Thus the colours on $q_1,\ldots,q_r$ alternate between $t$ and $\beta_t$. The chosen initial colour and the parity of $r$ give $f(q_r)=t$. For $r=1$ this follows directly from the colour assigned to $K_1$.

For (b), $q_1$ is defined, so let $r\geq2$ be the first failed choice. The vertices $q_{r-1}$ and $u_r$ exist but have no common neighbour; Observation~\ref{obs:common}(a) makes them adjacent in $G$. Use $\psi_{r-1,1}$ on the preceding blocks and give all of $K_r$ colour $1$. Part (a) and Corollary~\ref{cor:block}(b) force both $q_{r-1}$ and $u_r$ to colour $1$ in any extending colouring, contradicting their adjacency. Extend the assignment arbitrarily to the later blocks. Finding the first failed choice and specifying the assignment takes polynomial time.

For (c), let $f$ be a $3$-colouring of $G$ extending $\tau_{j,t}$ and suppose that $u_j,u'_j$ receive different colours other than $t$. Write $q_k=q_k(\mathbf{x})$, $q'_k=q_k(\mathbf{x}')$ and $u'_k=w_{K_k}(x'_k)$ for $k\in[m]$. First suppose $j>1$. By part (a), $q_{j-1}$ and $q'_{j-1}$ both receive colour $t$. Consider the walks
\[
 u_j,q_j,q_{j+1},\ldots,q_m
 \qquad\text{and}\qquad
 u'_j,q'_j,q'_{j+1},\ldots,q'_m.
\]
The first edge in each walk exists by the definition of $q_j$ or $q'_j$. Subsequent edges exist by the common-neighbour choices. The vertices $q_j,q'_j$ avoid $t$ because they are adjacent to $q_{j-1},q'_{j-1}$. For $k>j$, the assignment on $K_k$ gives both $u_k,u'_k$ colour $t$, so $q_k,q'_k$ avoid $t$. The initial vertices avoid $t$ by assumption. Hence both walks use only the other two colours. They have the same length, $m-j+1$, and the same final vertex, $q_m=q'_m$. Alternating backwards from that vertex forces $f(u_j)=f(u'_j)$, a contradiction.

If $j=1$, use the walks $u_1=q_1,q_2,\ldots,q_m$ and $u'_1=q'_1,q'_2,\ldots,q'_m$. Every later vertex avoids $t$ for the same reason. Both walks have length $m-1$, and the conclusion follows by alternation, including length $0$ when $m=1$. If $j=m>1$, the walks in the preceding paragraph have length $1$. Repeated vertices and intersections between the walks do not affect the argument.
\end{proof}

Part (c) requires equality of the actual vertices $q_m(\mathbf{x})$ and $q_m(\mathbf{x}')$. The fixed blocks alone do not imply this equality: different input tuples can produce different selected vertices. The conclusion also leaves open the possibility that $u_j$ or $u'_j$ has colour $t$. We next use a row and a column to rule out both possible pairs of colours at the selected vertices.

\section{Arrays and equality of input colours}\label{sec:arrays}

Under $\eta$, an input of colour $1$ gives a selected vertex of colour $1$, while an input of colour $2$ gives a selected vertex of colour $2$ or $3$. Suppose the corresponding row sequences have the same last vertex and the corresponding column sequences have the same last vertex. We apply Lemma~\ref{lem:sequence}(c) with $t=3$ in the row and $t=2$ in the column, using the assignments prescribed by the lemma. The row rules out the pair $\{1,2\}$ at the selected vertices and the column rules out $\{1,3\}$. The array only indexes the blocks and inputs; it imposes no grid adjacencies on $G$.

\subsection{A \texorpdfstring{$3\times3$}{3 by 3} example}

Fix nine pairwise disjoint blocks $K_{i,j}$, with $(i,j)\in[3]^2$, each satisfying \eqref{eq:total}. Choose an array $X=(x_{i,j})\in V(G)^{3\times3}$ and put $u_{i,j}=w_{K_{i,j}}(x_{i,j})$. The input entries are arbitrary vertices of $G$. They may repeat and may belong to the blocks. The $108$ vertices in the blocks are fixed and distinct; they do not change when $X$ changes.

Apply the sequence construction separately to each row and each column. For the middle row and column, write
\[
\begin{aligned}
 q_1&=u_{2,1}, & p_1&=u_{1,2},\\
 q_2&=\cn(q_1,u_{2,2}), & p_2&=\cn(p_1,u_{2,2}),\\
 q_3&=\cn(q_2,u_{2,3}), & p_3&=\cn(p_2,u_{3,2}).
\end{aligned}
\]
These are choices of vertices of $G$. The two sequences use $u_{2,2}$ as a common input. If a sequence is undefined, Lemma~\ref{lem:sequence}(b) gives a forbidden assignment on its blocks, which we extend arbitrarily to the other blocks. For the comparison below, suppose the sequences are defined.

A second array $X'$ uses the same blocks. Write $u'_{i,j}=w_{K_{i,j}}(x'_{i,j})$ and define the row vertices $q'_1,q'_2,q'_3$ and column vertices $p'_1,p'_2,p'_3$ by the same rules. Suppose that $q_3=q'_3$ and $p_3=p'_3$. These are additional assumptions about the selected vertices, not consequences of using the same blocks. No equality between $q_3$ and $p_3$ is required.

Assign colours to the blocks according to the following array; an entry $t$ means that every vertex in that block receives colour $t$:
\[
 \begin{pmatrix}1&2&1\\3&\eta&3\\1&2&1\end{pmatrix}.
\]
At the central block, $\eta$ gives colours $3,1,1,1$ to each ordered $4$-tuple. The assignments do not depend on $X$ or $X'$. Let $f$ be a $3$-colouring extending this assignment and suppose that $f(x_{2,2})=1$ and $f(x'_{2,2})=2$. Corollary~\ref{cor:block}(b) gives $f(u_{2,2})=1$ and $f(u'_{2,2})\in\{2,3\}$.

If $f(u'_{2,2})=2$, use the row. The assigned colours force $q_1,q'_1,u_{2,3},u'_{2,3}$ to colour $3$. Thus $q_2,q'_2,q_3,q'_3$ avoid colour $3$. The walks $u_{2,2},q_2,q_3$ and $u'_{2,2},q'_2,q'_3$ have colours $1,2,1$ and $2,1,2$, respectively. This contradicts $q_3=q'_3$. Hence $f(u'_{2,2})=3$.

Now use the column. Its assigned colours force $p_1,p'_1,u_{3,2},u'_{3,2}$ to colour $2$. The walks $u_{2,2},p_2,p_3$ and $u'_{2,2},p'_2,p'_3$ then have colours $1,3,1$ and $3,1,3$, contradicting $p_3=p'_3$. Therefore the input colours $1,2$ at the middle position are impossible under this assignment. Interchanging $X$ and $X'$ also excludes the order $2,1$.

The same comparison works at a boundary position, with a different assignment on the blocks. Consider the position $(3,3)$. We now use $q_1,q_2,q_3$ and $p_1,p_2,p_3$ for the third row and third column, respectively, and similarly for $X'$. Again suppose that $q_3=q'_3$ and $p_3=p'_3$. Give $K_{3,1},K_{3,2}$ colours $1,2$ to force the second row vertex to colour $3$. Give $K_{1,3},K_{2,3}$ colours $1,3$ to force the second column vertex to colour $2$, and use $\eta$ on $K_{3,3}$. The row comparison uses the walks $u_{3,3},q_3$ and $u'_{3,3},q'_3$ of length $1$; the column comparison uses $u_{3,3},p_3$ and $u'_{3,3},p'_3$, also of length $1$. The preceding row blocks and column blocks are disjoint, so their assignments can be combined. The general definition below treats every position, including the first and last positions of a row or column.

\subsection{The row and column vertices for a general array}

Fix $m\geq1$. Let $M$ be a set of $12m^2$ vertices, partitioned into pairwise disjoint blocks $K_{i,j}$ for $(i,j)\in[m]^2$, each satisfying \eqref{eq:total}. For $X=(x_{i,j})\in V(G)^{m\times m}$, put $u_{i,j}(X)=w_{K_{i,j}}(x_{i,j})$. In row $i$, define $q_{i,1}(X)=u_{i,1}(X)$ and $q_{i,r}(X)=\cn(q_{i,r-1}(X),u_{i,r}(X))$ for $2\leq r\leq m$. In column $j$, define $p_{1,j}(X)=u_{1,j}(X)$ and $p_{r,j}(X)=\cn(p_{r-1,j}(X),u_{r,j}(X))$ for $2\leq r\leq m$. A choice is undefined if an earlier choice in its sequence is undefined or the indicated common neighbour does not exist.

When all sequences are defined, record their last vertices in the fixed order
\begin{equation}\label{eq:single-list}
 R^\circ(X)=\bigl(q_{1,m}(X),\ldots,q_{m,m}(X),
                         p_{m,1}(X),\ldots,p_{m,m}(X)\bigr).
\end{equation}
This is an ordered list of $2m$ vertices of $G$, with repetitions allowed. If a sequence is undefined, leave $R^\circ(X)$ undefined. Calculating this list requires only the graph, the fixed blocks and the input array; no colours are assigned.

For each fixed position $(i,j)$, define an assignment $\rho^\circ_{i,j}$ on $M$ as follows. Use $\eta$ on $K_{i,j}$. On the other blocks of row $i$, use $\tau_{j,3}$ from the sequence construction; on the other blocks of column $j$, use $\tau_{i,2}$. Give colour $1$ to every vertex in the remaining blocks. The row and column share only $K_{i,j}$, so these assignments have disjoint domains. In particular, $\rho^\circ_{i,j}$ is fixed before choosing any input array.

\begin{lemma}\label{lem:array}
For the blocks and assignments above, the following hold.
\begin{enumerate}[(a)]
\item If $R^\circ(X)$ is undefined, we can compute in polynomial time an assignment on $M$ that no $3$-colouring of $G$ extends.
\item Suppose $R^\circ(X)$ and $R^\circ(X')$ are defined. Fix a position $(i,j)$ and suppose that $q_{i,m}(X)=q_{i,m}(X')$ and $p_{m,j}(X)=p_{m,j}(X')$. Then every $3$-colouring $f$ extending $\rho^\circ_{i,j}$ satisfies $\{f(x_{i,j}),f(x'_{i,j})\}\neq\{1,2\}$.
\end{enumerate}
\end{lemma}

\begin{proof}
For (a), choose an undefined row or column sequence and apply Lemma~\ref{lem:sequence}(b) to its blocks. Extend the resulting forbidden assignment arbitrarily to the remaining vertices of $M$.

For (b), suppose that a $3$-colouring $f$ of $G$ extending $\rho^\circ_{i,j}$ satisfies $\{f(x_{i,j}),f(x'_{i,j})\}=\{1,2\}$. By interchanging $X$ and $X'$ if needed, assume $f(x_{i,j})=1$ and $f(x'_{i,j})=2$. Put $u=u_{i,j}(X)$ and $u'=u_{i,j}(X')$. The assignment $\eta$ on $K_{i,j}$ gives $f(u)=1$ and $f(u')\in\{2,3\}$ by Corollary~\ref{cor:block}(b).

If $f(u')=2$, use row $i$. Its blocks are pairwise disjoint, its sequences for $X$ and $X'$ are defined, and the last vertices $q_{i,m}(X),q_{i,m}(X')$ are equal by hypothesis. The colouring extends $\tau_{j,3}$ on the other row blocks. Lemma~\ref{lem:sequence}(c) therefore excludes the colours $1,2$ at $u,u'$. If $f(u')=3$, use column $j$. The corresponding hypotheses hold with last vertices $p_{m,j}(X)=p_{m,j}(X')$ and assignment $\tau_{i,2}$. The same lemma excludes colours $1,3$ at $u,u'$. Both possibilities contradict the assumed colouring.
\end{proof}

Equality $R^\circ(X)=R^\circ(X')$ supplies the two equalities in part (b) for every position. A single position only uses its own row and column. For different positions we use different assignments $\rho^\circ_{i,j}$; the lemma does not assert all conclusions under a common assignment on $M$.

\subsection{An assignment forcing equal input colours}

To exclude every pair of distinct input colours at a chosen position, use three pairwise disjoint sets $S_1,S_2,S_3$, each containing $12m^2$ vertices, and put $S=S_1\cup S_2\cup S_3$. For each $\gamma\in[3]$, partition $S_\gamma$ into $m^2$ blocks $K^\gamma_{i,j}$, $(i,j)\in[m]^2$, and fix the ordered partition of each block into $4$-tuples. These choices are fixed using the vertex ordering. The same array $X$ is used in all three collections. Write $q^\gamma_{i,r}(X)$ and $p^\gamma_{r,j}(X)$ for the corresponding row and column vertices.

When every block satisfies \eqref{eq:total}, each collection defines the list
\[
 R_\gamma(X)=\bigl(q^\gamma_{1,m}(X),\ldots,q^\gamma_{m,m}(X),
                        p^\gamma_{m,1}(X),\ldots,p^\gamma_{m,m}(X)\bigr)
\]
as in \eqref{eq:single-list}, possibly undefined. If all three lists are defined, set $R(X)=(R_1(X),R_2(X),R_3(X))\in V(G)^{6m}$. Thus $R(X)$ is the ordered list obtained by concatenating the three lists of actual graph vertices. Otherwise, leave $R(X)$ undefined. Equality of $R(X)$ and $R(X')$ means equality of every corresponding graph vertex, not merely equality of colours. It is an additional condition on the arrays; it need not hold for arbitrary arrays.

The sizes of the objects are recorded in Table~\ref{tab:sizes}. The entries of $X'$ are counted separately in the same way as those of $X$. Input entries may repeat, may coincide between arrays, and may belong to $S$. Selected row and column vertices may also repeat.

\begin{table}[htbp]
\caption{Sizes for the three collections together. The same input array is used in each collection. Counts of input and recorded entries need not be counts of distinct vertices.}
\label{tab:sizes}
\centering
\begin{tabular}{lrrr}
\toprule
Quantity & $m=3$ & General $m$ & $m=12$\\
\midrule
Blocks & $27$ & $3m^2$ & $432$\\
Distinct vertices in $S$ & $324$ & $36m^2$ & $5{,}184$\\
Entries of each input array & $9$ & $m^2$ & $144$\\
Entries of $R(X)$ & $18$ & $6m$ & $72$\\
\bottomrule
\end{tabular}
\end{table}

For $\gamma\in[3]$, let $\pi_\gamma$ exchange colours $3$ and $\gamma$, with $\pi_3$ the identity. This permutation is its own inverse and takes $\{1,2\}$ to $[3]\setminus\{\gamma\}$. Let $\rho^{\circ,\gamma}_{i,j}$ be the assignment of Lemma~\ref{lem:array} on $S_\gamma$. Define $\rho_{i,j}$ on $S$ by giving it the restriction $\pi_\gamma\circ\rho^{\circ,\gamma}_{i,j}$ on each $S_\gamma$. The three restrictions are compatible because their domains are disjoint. Each assignment $\rho_{i,j}$ depends on the position and the fixed partitions of $S$, but not on $X$ or $X'$.

\begin{lemma}\label{lem:equal}
Let $S$ be a set of $36m^2$ vertices with the partitions above.
\begin{enumerate}[(a)]
\item If a block fails \eqref{eq:total}, or if all blocks satisfy \eqref{eq:total} and we are given an array $X$ for which $R(X)$ is undefined, we can compute in polynomial time an assignment on $S$ that no $3$-colouring of $G$ extends.
\item Suppose every block satisfies \eqref{eq:total}. For each position $(i,j)$, the fixed assignment $\rho_{i,j}$ has the following property: for every pair $X,X'$ with $R(X)=R(X')$ defined, every $3$-colouring $f$ of $G$ extending $\rho_{i,j}$ satisfies $f(x_{i,j})=f(x'_{i,j})$.
\end{enumerate}
\end{lemma}

\begin{proof}
For (a), a block failing \eqref{eq:total} supplies a forbidden assignment by Corollary~\ref{cor:block}(a). Otherwise, an undefined list $R(X)$ has some $R_\gamma(X)$ undefined, and Lemma~\ref{lem:array}(a) supplies a forbidden assignment on $S_\gamma$. In either case extend the assignment to $S$ by giving colour $1$ to the remaining vertices.

For (b), fix $(i,j)$ and a $3$-colouring $f$ extending $\rho_{i,j}$. Suppose $f(x_{i,j})\neq f(x'_{i,j})$, and let $\gamma$ be the colour missing from this pair. The colouring $f'=\pi_\gamma\circ f$ gives these inputs colours $1,2$ in some order. On $S_\gamma$, it extends $\pi_\gamma\circ\pi_\gamma\circ\rho^{\circ,\gamma}_{i,j}=\rho^{\circ,\gamma}_{i,j}$. Equality of the complete lists supplies $q^\gamma_{i,m}(X)=q^\gamma_{i,m}(X')$ and $p^\gamma_{m,j}(X)=p^\gamma_{m,j}(X')$. All sequences are defined, so Lemma~\ref{lem:array}(b), applied in this collection to $f'$, rules out the pair $1,2$. This is a contradiction.
\end{proof}

The order of choices in part (b) is important. The blocks and the position determine $\rho_{i,j}$ before any pair of arrays is considered. The same assignment therefore makes all the equalities obtained from all such pairs hold simultaneously. The conclusion concerns the two entries at that position; equality of colours at another position is guaranteed under its own assignment. In particular, we will choose a useful position rather than impose the assignments for all positions at once.

\section{Forced monochromatic components}\label{sec:quotient}

For this construction, let $G$ have diameter at most $2$. Fix an integer $m\geq1$ and a set $S\subseteq V(G)$ of $36m^2$ vertices partitioned as in Section~\ref{sec:arrays}. Suppose all blocks satisfy \eqref{eq:total} and $R(X)$ is defined for every input array. Any failure would already give a forbidden assignment by Lemma~\ref{lem:equal}(a).

For each position $(i,j)\in[m]^2$, form a graph $H_{i,j}$ with vertex set $V(G)$. Begin with no edges and inspect all pairs of arrays $X,X'$. If $R(X)\neq R(X')$, add nothing. If the lists agree and $x_{i,j}\neq x'_{i,j}$, add the edge $x_{i,j}x'_{i,j}$ to $H_{i,j}$. Equivalently, distinct vertices $v,z$ are adjacent in $H_{i,j}$ precisely when some pair of arrays with equal lists has $x_{i,j}=v$ and $x'_{i,j}=z$. An edge of $H_{i,j}$ need not be an edge of $G$. The arrays determine which pairs of original graph vertices to join; the arrays themselves are not vertices of $H_{i,j}$.

By Lemma~\ref{lem:equal}(b), every edge $vz$ of $H_{i,j}$ forces $f(v)=f(z)$ in every $3$-colouring $f$ of $G$ extending $\rho_{i,j}$. A path in $H_{i,j}$ therefore forces all its vertices to have the same colour. For example, witnesses for edges $vz$ and $zt$ may use different pairs of arrays and different values of $R$. They still force $f(v)=f(z)=f(t)$ because they share the actual vertex $z$ and use the same fixed assignment $\rho_{i,j}$. They need not supply a direct witness for an edge $vt$.

Let $\mathcal P_{i,j}$ be the partition of $V(G)$ into the vertex sets of the components of $H_{i,j}$, and put $k_{i,j}=|\mathcal P_{i,j}|$. Every part is monochromatic under every colouring extending $\rho_{i,j}$; the parts need not induce complete graphs in $H_{i,j}$. There are $m^2$ such auxiliary graphs and partitions. Our aim is to find a position with few parts and use the assignment for that position.

\subsection{Counting the components}

The list $R(X)$ determines the part of $\mathcal P_{i,j}$ containing $x_{i,j}$. Indeed, if $R(X)=R(X')$, their entries at this position are either the same vertex or adjacent in $H_{i,j}$. They consequently belong to the same component of $H_{i,j}$. Thus arrays whose entries at some position belong to different components of the corresponding auxiliary graph cannot have equal lists.

\begin{lemma}\label{lem:count}
Let $m\geq1$ be an integer, let $G$ have $n\geq1$ vertices, and suppose $R$ is defined on every array in $V(G)^{m\times m}$, with values in $V(G)^{6m}$. Define $H_{i,j}$ and $\mathcal P_{i,j}$ from equality of lists as above. Then $\prod_{(i,j)\in[m]^2}|\mathcal P_{i,j}|\leq n^{6m}$. In particular, some position has at most $n^{6/m}$ components.
\end{lemma}

\begin{proof}
Choose a part $A_{i,j}\in\mathcal P_{i,j}$ independently for every position. Each part is non-empty, so choose $x_{i,j}\in A_{i,j}$ to obtain an array $X$. Fix one such array for each combination of parts. This is possible because input entries may be any vertices and may repeat; no adjacency or disjointness condition restricts their simultaneous choice.

Consider arrays $X,X'$ chosen for different combinations. At some position $(i,j)$, their entries lie in different parts of $\mathcal P_{i,j}$. These entries are distinct. If $R(X)=R(X')$, the definition of $H_{i,j}$ would join them by an edge and place them in the same component, a contradiction. Thus the chosen arrays have pairwise different lists. There are $\prod_{i,j}|\mathcal P_{i,j}|$ combinations and at most $n^{6m}$ possible lists, proving the bound. If every factor exceeded $n^{6/m}$, their product over the $m^2$ positions would exceed $(n^{6/m})^{m^2}=n^{6m}$. Hence some factor is at most $n^{6/m}$.
\end{proof}

We now choose $m=12$. Then $n^{6/m}=\sqrt n$. The construction uses $|S|=36m^2=5{,}184$ prescribed vertices, $144$ positions and lists of length $72$. The smaller $3\times3$ example explains the colour comparison, but does not give a size reduction from this counting bound. The choice $m=12$ makes the bound on the number of components a square root.

\subsection{Identifying the components}

We first state the graph operation and its colour restrictions. For a partition $\mathcal P$ of $V(G)$ into non-empty independent sets in $G$, let $G/\mathcal P$ have vertex set $\mathcal P$. Distinct parts $A,B$ are adjacent in $G/\mathcal P$ if some edge of $G$ has a vertex in each. Given lists $L$ on $G$, give the vertex corresponding to $A$ the list $(L/\mathcal P)(A)=\bigcap_{x\in A}L(x)$. An empty intersection makes the resulting instance uncolourable.

\begin{lemma}\label{lem:quotient}
Let $(G,L)$ be an instance of \LC\ with diameter at most $2$, and let $\mathcal P$ partition $V(G)$ into non-empty independent sets. The graph $G/\mathcal P$ has diameter at most $2$. The instance $(G/\mathcal P,L/\mathcal P)$ is colourable if and only if $(G,L)$ has a colouring constant on each part of $\mathcal P$.
\end{lemma}

\begin{proof}
Given a colouring of $(G,L)$ constant on each part, colour each vertex of $G/\mathcal P$ with the common colour of the vertices in the corresponding part. This belongs to the intersection of the lists. Every edge of $G/\mathcal P$ comes from an edge of $G$, so its vertices receive different colours. Conversely, given a colouring of $(G/\mathcal P,L/\mathcal P)$, give each vertex of $G$ the colour of its part. This respects its list. Every edge of $G$ joins distinct parts because the parts are independent, and those parts are adjacent in $G/\mathcal P$. Thus the resulting map is a colouring.

For the diameter assertion, choose distinct parts $A,B$ and vertices $x\in A$, $y\in B$. If $xy\in E(G)$, then $A,B$ are adjacent in the quotient. Otherwise, $x,y$ have a common neighbour $z$ in $G$. Independence of $A,B$ implies that the part containing $z$ differs from both. This part is adjacent to $A$ and $B$ in the quotient. The diameter is therefore at most $2$.
\end{proof}

\begin{lemma}\label{lem:reduction}
Let $s=5{,}184$, and let $(G,L)$ be an instance of \LC\ of diameter at most $2$ on $n\geq s$ vertices. For any set $S\subseteq V(G)$ of size $s$, we can find in polynomial time either a forbidden assignment on $S$, or an assignment $\sigma$ on $S$ and a \LC\ instance $(Q,L_Q)$ such that $Q$ has diameter at most $2$ and $1\leq |V(Q)|\leq\sqrt n$, and $(Q,L_Q)$ is colourable if and only if some colouring of $(G,L)$ extends $\sigma$.
\end{lemma}

\begin{proof}
If $G[S]$ has an edge, assign colour $1$ to both vertices of that edge and arbitrary colours to the rest of $S$. This is forbidden. We may therefore assume that $S$ is independent. Partition $S$ into the three collections of $12^2$ blocks used above. Check \eqref{eq:total} for every block. If every block satisfies \eqref{eq:total}, evaluate $R(X)$ for every $X\in V(G)^{12\times12}$. If a block fails \eqref{eq:total} or some list is undefined, Lemma~\ref{lem:equal}(a) supplies a forbidden assignment on $S$.

Otherwise, form the $144$ auxiliary graphs and their component partitions. By Lemma~\ref{lem:count}, some position $(i,j)$ has $k_{i,j}\leq\sqrt n$. Fix such a position, put $\mathcal P=\mathcal P_{i,j}$ and $\sigma=\rho_{i,j}$, and restrict the lists by setting $L_\sigma(x)=L(x)\cap\{\sigma(x)\}$ for $x\in S$ and $L_\sigma(x)=L(x)$ otherwise. A colouring of $(G,L_\sigma)$ is exactly a colouring of $(G,L)$ extending $\sigma$. Every such colouring is constant on each part of $\mathcal P$.

If a part contains an edge of $G$, that monochromaticity is impossible, so return $\sigma$ as a forbidden assignment. Otherwise all parts are non-empty independent sets in $G$. Apply Lemma~\ref{lem:quotient} to define $(Q,L_Q)=(G/\mathcal P,L_\sigma/\mathcal P)$. It has diameter at most $2$ and between $1$ and $\sqrt n$ vertices. Every colouring of $(G,L_\sigma)$ is constant on the parts, so the lemma gives precisely the required equivalence. In particular, the quotient represents extension of $\sigma$, not the unrestricted colouring question for $(G,L)$.

All the constructions take polynomial time. There are $n^{144}$ input arrays, and at most $n^{288}$ pairs of arrays to inspect when forming the auxiliary graphs. Each common-neighbour choice, list comparison, component computation and list intersection takes polynomial time. These exponents are constants. The assignment $\rho_{i,j}$ is computed directly from the ordered blocks using $\eta$, the row and column assignments $\tau_{j,3}$ and $\tau_{i,2}$, colour $1$ on the remaining blocks, and the permutations $\pi_\gamma$.
\end{proof}

\section{Proof of the main theorem}\label{sec:main-proof}
We now combine Lemmas~\ref{lem:forbidden} and~\ref{lem:reduction} into a recursive algorithm and verify its correctness and polynomial running time.

\begin{proof}[Proof of Theorem~\ref{thm:main}]
Let $s=5{,}184$. Given an instance $(G,L)$ of \LC\ on $n$ vertices in which $G$ has diameter at most $2$, the algorithm proceeds as follows.

If $n<s$, test all $3^n$ maps $V(G)\to[3]$ directly, including the unique empty map when $n=0$, and return yes if and only if one is a colouring of $(G,L)$.

If $n\geq s$, consider every $s$-element subset $S\subseteq V(G)$ and apply Lemma~\ref{lem:reduction}. If it returns a forbidden assignment on $S$, store it as $\theta_S$. If it returns an assignment $\sigma$ and a quotient instance $(Q,L_Q)$, solve $(Q,L_Q)$ recursively. If the recursive call returns yes, stop and return yes; otherwise, store $\sigma$ as $\theta_S$. Once every $s$-set has been considered, return the answer of Lemma~\ref{lem:forbidden} on $(G,L)$ with the stored assignments $\{\theta_S\}$.

Correctness follows by strong induction on $n$. For $n<s$, exhaustive search is exact. For $n\geq s$, every recursive call is made on an instance $(Q,L_Q)$ of diameter at most $2$ with $1\leq |V(Q)|\leq\lfloor\sqrt n\rfloor<n$ vertices. The induction hypothesis therefore applies. Together with the equivalence in Lemma~\ref{lem:reduction}, it shows that a yes answer from a recursive call guarantees a colouring of $(G,L)$, whereas a no answer certifies that $\sigma$ is forbidden for $(G,L)$. Thus, if the algorithm reaches its final step, every stored assignment $\theta_S$ is forbidden. Since $n\geq s\geq2$, all hypotheses of Lemma~\ref{lem:forbidden} hold, and it decides $(G,L)$ correctly.

The decrease from $n$ to at most $\sqrt n$ is what keeps the recursive algorithm polynomial. Successive instance sizes are bounded by $n,n^{1/2},n^{1/4},\ldots$. If the work and number of calls at size $r$ are bounded by a fixed power $r^C$, the exponents contributed along the recursion are bounded by the geometric sum $C+C/2+C/4+\cdots=2C$. We give the induction with the constants included.

For the running time, the empty graph takes constant time and never arises inside a recursive call from $n\geq s$. For $n\geq1$, let $T(n)\geq1$ be the maximum running time over all instances of \LC\ of diameter at most $2$ with between $1$ and $n$ vertices, and set $D=T(s-1)\geq1$. By Lemmas~\ref{lem:forbidden} and~\ref{lem:reduction}, there is a constant integer $C\geq s+1$ such that, on every such instance with $m\geq s$ vertices, the non-recursive work plus $\binom{m}{s}$, an upper bound on the number of recursive calls, is at most $m^C$.

We prove by strong induction on $n$ that $T(n)\leq Dn^{2C}$ for all $n\geq1$. For $1\leq n<s$, this holds since $T(n)\leq D\leq Dn^{2C}$. Let $n\geq s$, and consider an instance on $m\in[n]$ vertices. If $m<s$, its running time is at most $D\leq Dn^{2C}$. Otherwise, $s\leq m\leq n$, and each recursive call has between $1$ and $\lfloor\sqrt m\rfloor\leq\lfloor\sqrt n\rfloor<n$ vertices. Each call therefore takes at most $T(\lfloor\sqrt n\rfloor)$ steps. Since this quantity is at least $1$, it also absorbs the non-recursive work, giving a total of at most
\[
m^C T(\lfloor\sqrt n\rfloor)\leq n^C D(\sqrt n)^{2C}=Dn^{2C}
\]
steps by the induction hypothesis. Thus $T(n)\leq Dn^{2C}$. The input specifies a simple graph and lists on $n$ vertices, so the running time is polynomial in the input size.
\end{proof}

Since vertex lists are part of the input, we can use the decision algorithm of Theorem~\ref{thm:main} to find a colouring in polynomial time whenever one exists. Once an instance is known to be colourable, consider the vertices $v$ one by one. Test each colour $c\in L(v)$ by temporarily replacing $L(v)$ with $\{c\}$, and fix $L(v)=\{c\}$ for the first choice for which the current instance remains colourable. The graph is unchanged, so it still has diameter at most $2$. There are at most $3n$ calls to the decision algorithm, and the resulting singleton lists specify a colouring.

The exponent arising from Lemmas~\ref{lem:forbidden} and~\ref{lem:reduction} and the recursion is very large. Bringing that exponent down to a modest constant, or finding a direct polynomial-time algorithm that avoids recursing over all $s$-element vertex sets, remains an appealing open problem.

\section*{Acknowledgements}

The authors acknowledge the use of Astra 6.2 and Astra 6.3 during the research process. Astra 6.2 found a first proof of the main result on 19 November 2026. Astra 6.3 subsequently assisted in developing the proof and drafting the manuscript. The authors independently checked the proof and take full responsibility for its contents.


\bibliography{references}
\end{document}